\documentclass[runningheads]{llncs}
\usepackage[T1]{fontenc}
\usepackage[utf8]{inputenc}
\usepackage{graphicx}
\usepackage{booktabs}
\usepackage{tabularx}
\usepackage{array}
\PassOptionsToPackage{hyphens}{url}
\usepackage{url}
\usepackage[hidelinks]{hyperref}

\title{When Automation Acts: Accountability Gaps in AI-Enabled SIEM/SOAR}
\titlerunning{When Automation Acts: Accountability Gaps in AI-Enabled SIEM/SOAR}

\author{Ugbede Ibrahim\thanks{Corresponding authors: Ugbede Ibrahim
(\email{u.ibrahim3@unimail.derby.ac.uk}) and Yan Lin Aung
(\email{y.aung@derby.ac.uk}).}
\and Yan Lin Aung\textsuperscript{\ensuremath{\star}}
\and Hong Qing Yu}
\authorrunning{U. Ibrahim et al.}
\institute{University of Derby, Derby, United Kingdom}
\hypersetup{pdftitle={When Automation Acts: Accountability Gaps in AI-Enabled SIEM/SOAR},pdfauthor={Ugbede Ibrahim, Yan Lin Aung, Hong Qing Yu}}

\begin{document}
\maketitle

\begin{abstract}
Artificial intelligence is increasingly embedded within Security Information and Event Management (SIEM) and Security Orchestration, Automation and Response (SOAR) systems deployed in security operations centres.
Existing governance approaches frequently treat these technologies as a unified category of AI-enabled cyber defence, a framing that obscures substantive differences in decisional authority, operational consequence and accountability structure.
This paper contends that AI-enabled SIEM and SOAR constitute distinct governance objects requiring separate analytical treatment: SIEM systems principally shape analyst attention through prioritisation and suppression, whereas SOAR systems may execute consequential operational interventions autonomously, including account disablement, host isolation and traffic blocking.
Drawing on socio-technical systems theory and conceptual analysis grounded in UK financial services regulation, the paper develops the concept of the active-decisional accountability gap to explain how responsibility becomes fragmented across vendors, integrators, operators and deploying organisations when cybersecurity automation moves from passive classification to active intervention.
A three-part accountability taxonomy is proposed, comprising the explainability ceiling, the configuration-to-authority gap and the intervention feasibility gap.
The paper further contends that human factors considerations, including automation bias, trust calibration, interface design and operator deskilling, are structural preconditions of effective oversight rather than peripheral usability concerns.
\end{abstract}


\section{Introduction}

Artificial intelligence is increasingly embedded within security operations centres (SOCs) to support alert triage, signal prioritisation, enrichment and automated response.
The organisational rationale is clear enough: high alert volumes, staffing shortages, rapid attack timelines and regulatory resilience obligations collectively push organisations toward greater automation~\cite{isc22023,ncsc2023caf,ponemon2020soc}.
Yet governance discourse has tended to collapse distinct forms of automation into a single category of AI-enabled cyber defence, obscuring meaningful differences in consequence, controllability and accountability.

To illustrate these distinctions conceptually, a plausible UK financial services institution functions as a representative case scenario throughout.
Wider UK cybersecurity contexts include BT Group's automated threat-management partnership~\cite{bt2023googlecloud}, the health and social care cybersecurity strategy for England~\cite{nhsengland2023cyber} and the NCSC-supported response to the 2024 Transport for London cyber incident~\cite{tfl2024commissioner}.
In this scenario, the institution uses Splunk Enterprise Security as its primary SIEM and Splunk SOAR to automate threat enrichment, risk scoring and case routing.
The platform ingests telemetry from networks, endpoints, cloud environments and payment systems to support continuous security operations.
The integrated SIEM--SOAR workflow is informed by Splunk's published product description~\cite{splunk2024integrated}; the institutional configuration is illustrative.

Human oversight remains central to this architecture.
While low-risk alerts may be closed automatically, high-impact actions such as account suspension, firewall modification or endpoint isolation require explicit analyst approval.
This structure supports compliance with UK operational resilience requirements~\cite{fcapra2021ps213}, DORA incident management obligations~\cite{dora2022} and UK GDPR provisions governing significant automated decision-making~\cite{gdpr2016article22}.

The scenario illustrates the three accountability gaps analysed in this paper.
The explainability ceiling arises from vendor-supplied detection logic that cannot be fully audited by the deploying institution.
The configuration-to-authority gap reflects the structural separation between the engineers who design response playbooks and the analysts who bear responsibility for the actions those playbooks execute.
The intervention feasibility gap arises when analysts must rapidly approve or reject AI-generated action proposals with limited visibility into the reasoning that underlies them.

The paper's central argument is that AI-enabled SIEM and SOAR must be treated as analytically distinct governance objects.
SIEM primarily shapes visibility and analyst attention through scoring, ranking, correlation and suppression.
SOAR may trigger actions that directly alter access, connectivity or system state.
That shift from passive triage to active response changes the nature of oversight and intensifies the problem of distributed accountability.
Where SIEM suppression errors propagate into SOAR triggering logic, governance becomes compounded: the invisibility risks of omission and the legality risks of autonomous action can arise simultaneously, with no single actor responsible for the chain connecting them.

Four contributions follow from this argument.
The paper proposes a governance distinction between passive and active decisional AI in cybersecurity operations; develops the active-decisional accountability gap to explain why responsibility diffuses when automation moves from classification to intervention; introduces the three-part gap taxonomy described above; and argues that human-centred concerns are structural conditions of meaningful oversight rather than secondary design preferences.

\section{Background and Related Work}

Three bodies of scholarship directly inform the analytical framework developed here: research on human interaction with automation and usable security; studies of AI explainability and accountability; and the emerging regulatory and socio-technical literature on AI governance.
Operational data on SOC resourcing and alert volumes, which establishes the empirical backdrop for this paper's core claim, is addressed in the Introduction~\cite{ponemon2020soc,isc22023,ncsc2023caf} and is not restated in detail here.

The human-automation interaction literature provides the foundation for understanding why formal human presence does not guarantee substantive oversight.
The same automation that reduces operator workload also erodes the manual competence and situational awareness on which operators depend when systems fail~\cite{bainbridge1983ironies}.
In a cybersecurity context, this dynamic has a compounding character: the more effectively a SIEM suppresses low-priority alerts, the less exposure analysts receive to the reasoning required to evaluate borderline cases.
Over time, analysts may become progressively less capable of critically assessing system outputs precisely because those outputs have been reliable.
Governance frameworks that position automation as a remedy for staffing shortages must therefore also account for the deskilling dynamics that effective suppression logic tends to produce.

This paradox is given structural form by Parasuraman, Sheridan and Wickens, whose taxonomy of human interaction with automation maps directly onto the passive and active distinction developed in this paper.
Their model distinguishes levels of automation ranging from information acquisition through information analysis, decision selection and action implementation~\cite{parasuraman2000levels}.
AI-enabled SIEM operates principally at the information analysis level, scoring and ranking events while analysts retain decision authority.
AI-enabled SOAR extends automation to action implementation, executing playbooks that alter the operational environment.
The oversight mechanisms appropriate at the information analysis level, such as review, annotation and audit, are not adequate when automation reaches the action implementation level, where authority, reversibility and proportionality become the governing concerns.
This structural observation motivates the accountability taxonomy developed in Section~\ref{sec:gap}.

The calibration of reliance on automation is neither binary nor automatic.
Lee and See establish that operators can over-trust systems, accepting outputs by default, or under-trust them, ignoring outputs that would improve decisions, and that both failure modes carry governance risk~\cite{lee2004trust}.
In SIEM contexts, over-trust manifests as automation bias: analysts approve suppression decisions without substantively evaluating them, removing events from consideration without genuine human review.
Cummings documents this pattern in time-critical decision support environments, finding that operators systematically favour automation-suggested options even when independent evidence should prompt reconsideration~\cite{cummings2004automation}.
Parasuraman and Manzey trace a related phenomenon in complacency, describing a gradual reduction in monitoring behaviour as automation proves reliable, which leaves operators ill-prepared for failures at precisely the moments when errors are most consequential~\cite{parasuraman2010complacency}.
Together, these findings support the intervention feasibility gap's central claim: that a human approver operating under cognitive pressure and time constraint does not constitute substantive oversight.

Usable security research adds a structural dimension to this argument.
Poorly designed interfaces render nominally sufficient security controls practically ineffective in operational conditions~\cite{cranor2005security}, a finding borne out by studies demonstrating that security-conscious users frequently fail to operate controls correctly when interface friction is high~\cite{whitten1999johnny}.
Shneiderman frames human-centred AI as a design philosophy in which automation serves rather than substitutes for human agency, with controllability and auditability as its core requirements~\cite{shneiderman2020human}.
Applied to SOAR, this translates directly into a governance requirement: approval interfaces must provide adequate context, sufficient time and a genuine pathway for withholding consent.

The AI explainability and accountability literature establishes the normative basis for the explainability ceiling.
Accountability under law requires explanations comprehensible to the person responsible for a decision; where SIEM scoring models are opaque, analysts cannot meaningfully evaluate or challenge their outputs~\cite{doshivelez2017accountability}.
A stronger position holds that black-box models should not be used in high-stakes decision domains where interpretability is essential, because post-hoc explanations are inherently incomplete~\cite{rudin2019stop}.
Applied to security operations, these arguments converge on a governance requirement for local, decision-level explanations of individual action proposals rather than system-level documentation alone.

Socio-technical systems theory provides the overarching analytical frame.
System behaviour cannot be understood by examining technical components in isolation because accountability, oversight and governance emerge from the interaction between technical mechanisms and the organisational contexts in which they operate~\cite{selbst2019fairness}.
Normal accidents and the normalisation of deviance together explain why accountability failures in complex automated systems are structural features of distributed authority rather than products of individual negligence: harm arises from interactions across organisational and technical boundaries, not from isolated component failures~\cite{perrow1984normal,vaughan1996challenger}.
Yeung, and Wachter and Mittelstadt, extend this reasoning to the regulatory domain, arguing that explainability obligations must reach individual decision justification rather than resting at system-level documentation~\cite{yeung2018algorithmic,wachter2019reasonable}.
This body of theory motivates the paper's treatment of the SIEM--SOAR pipeline as a single governance object rather than a collection of independently governed components.

The EU AI Act provides a structured vocabulary of risk management, human oversight, logging and deployer responsibility, with territorial reach extending to EU-connected deployments~\cite{euaiact2024}.
The UK position remains principles-based and regulator-led~\cite{ukgov2023ai}.
For UK financial services firms with EU exposure, obligations derived from these different regulatory logics must be reconciled within a single governance architecture, a challenge addressed in Section~4.

\section{Analytical Positioning and Case Context}\label{sec:case}

This paper employs a conceptual analytical approach, drawing on socio-technical systems theory as a theoretical lens and on UK financial services regulation as an empirical anchor, to develop a governance framework for AI-enabled cybersecurity automation.
Three considerations justify this approach over an empirical study design at this stage.
First, governance failures in this domain are emerging more rapidly than operational datasets can capture, making conceptual clarification a prerequisite for well-designed empirical inquiry.
Second, the regulatory landscape governing AI-enabled security automation remains in active development, requiring the construction of a normative framework before systematic measurement is possible.
Third, the paper's primary contribution is an analytical vocabulary, specifically the active-decisional accountability gap and its constituent taxonomy, rather than descriptive findings about any particular deployment.
As such, the paper is more accurately characterised as a position paper and conceptual contribution than as an empirical study, and should be read accordingly.

A plausible UK financial services SOC serves as the organising case, grounding the governance argument in a defined regulatory and operational context.
The framework is intended to be applicable across comparable environments; extension to other sectors and jurisdictions is identified as a direction for future empirical work.
Any such extension through practitioner interviews, multi-site case studies or deployment data should be supported by appropriate ethics review, informed consent procedures and anonymisation protocols.

The scenario proceeds as follows.
A large UK financial services institution operates a dedicated Security Operations Centre staffed by approximately thirty analysts across three shifts, processing over fifty thousand log events per day drawn from roughly fifteen thousand managed endpoints, network devices, cloud workloads and third-party integrations.
An AI-enabled SIEM platform handles log aggregation, normalisation, correlation and risk-scored alert prioritisation, applying machine-learning-based suppression to reduce the analyst-visible alert queue to approximately two hundred items per day.
A SOAR platform sits downstream, executing pre-approved playbooks for a defined set of high-confidence threat scenarios including credential compromise, malware lateral movement and data exfiltration indicators.
Playbook actions include account disablement, host isolation, traffic blocking and automated ticket creation with escalation routing.

The organisation is supervised by the Financial Conduct Authority (FCA) and the Prudential Regulation Authority (PRA), is subject to DORA by virtue of its EU operations~\cite{dora2022}, processes personal data under UK GDPR, and is expected to align its cybersecurity practices with the NCSC Cyber Assessment Framework~\cite{ncsc2023caf}.
Its operational resilience framework reflects the requirements of PS21/3~\cite{fcapra2021ps213}.
The regulatory environment is dense and multi-layered; what is required is active governance integration across instruments not originally designed with AI-enabled security automation in mind.

Table~\ref{tab:comparison} sets out the analytical distinction central to this paper.
AI-enabled SIEM principally determines what analysts see and investigate: events falling below the system's confidence threshold are suppressed and do not enter the analyst queue.
AI-enabled SOAR may execute consequential actions that alter the rights, access and operational continuity of individuals and systems.
These two functions carry different accountability structures, different reversibility profiles and different legal implications, particularly in relation to automated decision-making under Article~22 of the UK GDPR~\cite{gdpr2016article22}.

\begin{table}[t]
\caption{Comparative characteristics of AI-enabled SIEM and SOAR}
\label{tab:comparison}
\centering
\small
\begin{tabular}{>{\raggedright\arraybackslash}p{2.50cm}|>{\raggedright\arraybackslash}p{4.25cm}|>{\raggedright\arraybackslash}p{5.25cm}}
\toprule
Dimension & AI-enabled SIEM & AI-enabled SOAR \\
\midrule
Primary function & Correlates, scores, prioritises and suppresses alerts & Executes or orchestrates response playbooks \\
Decision character & Passive decisional: shapes human attention & Active decisional: changes operational state \\
Typical human role & Reviews surfaced alerts; may challenge suppression & Approves, monitors or reverses actions in real time \\
Typical harm pattern & Omission, invisibility, delay, under-escalation & Wrongful disablement, disruption, disproportionate response \\
Core oversight challenge & Suppressed items may escape meaningful review; analyst deskilling over time & Approval must be timely, usable and cognitively feasible; genuine intervention capacity must be maintained \\
Key accountability gap & Explainability ceiling prevents challenge of suppression logic & Configuration-to-authority gap and intervention feasibility gap fragment responsibility for actions \\
\bottomrule
\end{tabular}
\end{table}

\section{Regulatory and Legal Analysis}

\subsection{The EU AI Act}

The EU AI Act provides the most structured existing vocabulary for analysing AI-enabled security tooling as a governance object~\cite{euaiact2024}.
It applies to providers and deployers of AI systems operating within the EU single market or affecting EU persons, a territorial reach that captures many UK financial institutions with EU operations or customers.

The Act's risk classification framework is analytically useful even where categorical classification remains contested.
SOAR systems that autonomously disable accounts or isolate hosts may attract scrutiny under Annex III, which covers AI systems used in critical infrastructure management and in contexts affecting access to essential services.
Even where a particular SOAR deployment falls outside a formally designated high-risk category, Articles 9, 13, 14 and 26 establish baseline governance requirements whose logic applies broadly.

Article 9 requires risk management proportionate to the system's risk profile.
For SOAR, this encompasses playbook risk assessment, threshold calibration and documentation of foreseeable harms including wrongful account disablement.
Article 13 requires transparency sufficient for deployers to interpret outputs and exercise oversight, which directly implicates SIEM suppression logic at the level of individual alert dispositions.
Article 14 requires effective human oversight, including the capacity to understand, monitor, interrupt and override automated decisions; mechanisms that are cognitively or temporally impracticable in operational conditions do not satisfy this provision.
Article 26 places specific obligations on deployers to maintain oversight operationally, establishing accountability alongside rather than displacing vendor responsibility.

\subsection{DORA and Financial-Sector Obligations}

DORA requires financial entities to maintain ICT risk management frameworks covering identification, protection, detection, response and recovery~\cite{dora2022}.
Its incident classification and reporting requirements apply directly to security automation failures: a SOAR action that incorrectly isolates a critical system constitutes an ICT incident attracting mandatory reporting obligations.

Third-party ICT risk management obligations under DORA require financial entities to oversee critical ICT providers including SIEM and SOAR vendors.
Where suppression logic or playbook execution is substantially determined by vendor-supplied models, the deploying organisation retains regulatory responsibility while facing practical constraints on its ability to audit or modify that logic.
Vendor opacity is not merely a governance inconvenience in this context; where it prevents adequate ICT risk oversight, it constitutes a potential DORA compliance failure.

\subsection{GDPR Article 22 and Automated Decision-Making}

Article 22 of the UK GDPR prohibits decisions based solely on automated processing that produce legal or similarly significant effects on individuals, subject to specified exceptions~\cite{gdpr2016article22}.
SOAR actions that disable employee accounts, block user-level network access or flag individuals for investigation may engage Article 22 where those actions carry a significant effect on data subjects.
The exceptions for contractual necessity or explicit consent are unlikely to apply broadly in employment or customer contexts without carefully designed governance structures.

Even where Article 22's prohibition is disapplied on a recognised lawful basis, affected individuals retain the right to a meaningful explanation of the automated logic applied to them and may have enforceable rights to challenge SOAR-generated actions.
Governance frameworks for AI-enabled SOAR in financial services must therefore integrate data protection impact assessment, Article 22 compliance analysis and individual rights procedures from the outset, rather than treating these as downstream legal questions.

\subsection{The UK Regulatory Landscape}

UK law presents a structured set of relevant obligations distributed across multiple instruments and regulators.
The FCA and PRA's policy statement on operational resilience (PS21/3) requires firms to identify important business services, set impact tolerances and demonstrate the ability to remain within those tolerances during severe but plausible disruptions~\cite{fcapra2021ps213}.
A SOAR-driven incident, whether resulting from a false positive playbook execution or a SOAR system failure, can constitute a threat to operational resilience within the scope of these requirements.

The Computer Misuse Act 1990 may be relevant where SOAR actions affect systems or data belonging to third parties, for example where a playbook blocks traffic at a shared infrastructure layer or disables accounts administered by a service provider.
The legal basis for automated action must be established at the playbook design stage rather than treated as a post-incident legal question.

The NCSC Cyber Assessment Framework provides outcome-based guidance relevant to both SIEM and SOAR governance, particularly in relation to security monitoring (Outcome B3) and response and recovery (Outcome C1)~\cite{ncsc2023caf}.
Aligning governance with CAF outcomes serves a dual purpose: strengthening operational security posture and supporting regulatory credibility with supervisors.

The governance challenge for UK organisations is one of active integration across these instruments.
The EU AI Act's more structured approach offers analytical clarity even for organisations not directly subject to it, and the NIST AI Risk Management Framework provides a complementary international reference for oversight design~\cite{nist2023airmf}.
Table~\ref{tab:regulatory} maps these obligations across SIEM and SOAR governance dimensions.

\begin{table}[t]
\caption{Comparative regulatory analysis}
\label{tab:regulatory}
\centering
\footnotesize
\begin{tabularx}{\textwidth}{>{\raggedright\arraybackslash}p{2.5cm} >{\raggedright\arraybackslash}X >{\raggedright\arraybackslash}X >{\raggedright\arraybackslash}X >{\raggedright\arraybackslash}X}
\toprule
Governance dimension & EU AI Act & UK approach & Implication for SIEM & Implication for SOAR \\
\midrule
Regulatory form & Binding AI obligations (Arts.~9, 13, 14, 26) & Principles-based; regulator-led & Structured suppression risk analysis & Clarifies accountability gaps in active response \\
Human oversight & Expressly required (Art.~14); feasibility conditions implied & Derived from existing duties; sector guidance & Suppression and review-feasibility questions & Approval quality and intervention feasibility \\
Traceability & Logging and documentation (Art.~13) & Distributed across overlapping regimes & Prioritisation and suppression audit & Action justification and DORA incident reporting \\
Deployer burden & Formally specified (Art.~26) & Integrative and interpretive across instruments & Workflow control and suppression governance & Authority mapping, playbook governance, pipeline review \\
Third-party risk & Obligations on providers and deployers separately & DORA adds mandatory ICT vendor oversight & Vendor opacity on scoring creates regulatory exposure & Vendor opacity on execution logic compounds accountability gap \\
\bottomrule
\end{tabularx}
\end{table}

\section{Human-Centred Security and Effective Oversight}\label{sec:human-centred}

Automation bias, trust miscalibration, explainability deficits, poorly designed approval interfaces and operator deskilling all bear directly on whether oversight is effective in practice~\cite{bainbridge1983ironies,lee2004trust,parasuraman2010complacency,shneiderman2020human}.
A human may be formally present in a SIEM or SOAR workflow yet functionally unable to exercise meaningful control.
Human-centred security is accordingly integral to governance rather than an optional supplement to it.
The operative question is not simply whether a human exists somewhere in the decisional chain, but whether that person can realistically understand, challenge or interrupt system behaviour at the moment it matters.

The concept of a human-out-of-the-loop (HOTL) condition requires careful definition.
HOTL does not refer exclusively to fully autonomous systems operating without human involvement.
Rather, it captures any condition in which human intervention is practically impossible despite formal human presence in the process, whether that impossibility arises from system speed, interface design, alert volume, cognitive load or time pressure.
In SIEM contexts, a suppressed alert creates a HOTL condition with respect to the suppression decision: no human reviews the event, and the analyst's nominal authority to intervene is never exercised because the event is invisible.
In SOAR contexts, an approval interface that presents action proposals in condensed, jargon-dense format under time pressure creates a HOTL condition with respect to the approval decision itself.
The analyst may click approve, but that action does not represent a genuine exercise of evaluative judgment.

Parasuraman et al.'s levels of automation taxonomy locates AI-enabled SIEM principally at Levels~5 to~6 and SOAR at Levels~8 to~9, where the system executes actions and informs the human only after the fact~\cite{parasuraman2000levels}.
At these higher levels, the temporal and cognitive conditions for meaningful oversight are qualitatively different from those appropriate to review-based oversight, and governance arrangements must specify mechanisms matched to the actual automation level rather than to an idealised model of human control.

Regular tabletop exercises, manual triage rotations and model challenge reviews address the deskilling risk directly, and should be understood as governance controls rather than merely training activities.
Each practice preserves the investigative capacity that reliable suppression automation gradually erodes, and each sustains the analyst competence on which any substantive override of SIEM or SOAR outputs depends.

Interface design is governance infrastructure, not an aesthetic concern.
When SOAR approval interfaces provide insufficient context, present proposals in opaque technical language or impose time pressure that forecloses genuine deliberation, the interface itself becomes a structural failure mechanism: routing decisions through a human approver does not satisfy oversight requirements if the conditions of that routing preclude genuine evaluation.

\begin{figure}[t]
\centering
\includegraphics[width=\textwidth]{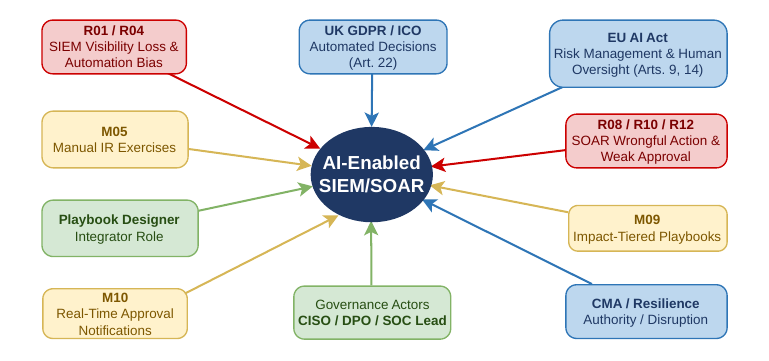}
\caption{Risk governance map of AI-enabled SIEM/SOAR deployment.
Risk factor, mitigation control, regulatory obligation and governance actor are colour-coded.}
\label{fig:risk-governance-map}
\end{figure}

\section{The Active-Decisional Accountability Gap}\label{sec:gap}

The active-decisional accountability gap is defined as a structural condition in which consequential automated cybersecurity actions are executed through distributed socio-technical systems whose authority structures, explainability mechanisms and intervention capacities are fragmented across organisational actors, such that no actor retains comprehensive accountability over the end-to-end decisional chain.
The definition draws on Perrow's analysis of normal accidents~\cite{perrow1984normal} and Vaughan's concept of the normalisation of deviance~\cite{vaughan1996challenger}.
The gap is not the product of negligence or isolated poor design; it is a structural feature of distributed automation operating across multiple layers of technical and organisational authority.
What distinguishes it from ordinary IT governance fragmentation is its location at the intersection of automated action and legal consequence: the chain from model output to operational intervention is not only distributed but consequential in ways that standard IT risk frameworks were not designed to address.

\begin{figure}[h]
\centering
\includegraphics[width=\textwidth]{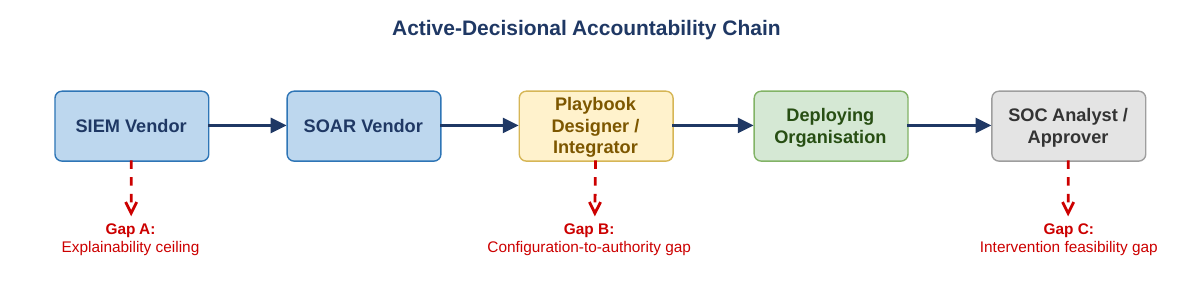}
\caption{Accountability chain and the three constituent gaps.}
\label{fig:accountability-chain}
\end{figure}

Three constituent gaps define the broader accountability gap, each representing a distinct structural failure point, as illustrated in the accountability chain diagram (Fig.~\ref{fig:accountability-chain}): Gap~A, the explainability ceiling; Gap~B, the configuration-to-authority gap; and Gap~C, the intervention feasibility gap.
Together, they explain why accountability does not flow coherently from system design through to operational outcome in active decisional AI deployments.

The artefact for this work is available at:  \url{https://bit.ly/siem-soar-ag}.

\subsection{Gap A: The Explainability Ceiling}

The explainability ceiling is the structural limit on human understanding of SIEM scoring and suppression logic, and its downstream effect on SOAR action accountability.
Where SIEM suppression decisions are produced by opaque machine-learning models, as is common in commercial AI-enabled SIEM platforms, analysts cannot reconstruct why a specific event was scored below the visibility threshold.
The event is invisible not only to the analyst reviewing the alert queue but, in principle, to any internal actor without access to the model's reasoning.
This produces accountability by absence: no one is responsible for the suppression decision because no one can evaluate it.

The problem compounds in SOAR contexts because triggering conditions typically depend on SIEM-surfaced signals.
Where suppression conceals a precursor event, or a miscalibrated score elevates a low-priority alert above the playbook threshold, the SOAR system executes on a flawed evidentiary basis, and no actor in the resulting chain holds full understanding of the causal path from model output to operational action.
The explainability ceiling is therefore a precondition for the other gaps rather than only a transparency concern in its own right.

\subsection{Gap B: The Configuration-to-Authority Gap}

The configuration-to-authority gap is the disconnect between the actors who configure SOAR response logic and those who bear legal and regulatory responsibility for the actions that logic executes.
Playbook designers, typically security engineers or systems integrators, make consequential determinations about what triggers an automated response, what form that response takes, how forceful it should be and under what conditions it should be reversed.
These determinations embed judgments about proportionality, legality and risk tolerance.
Playbook designers, however, typically do not hold legal authority within the deploying organisation; they are not authorised signatories, compliance officers or accountable executives.

Deploying organisations hold formal legal accountability for actions executed by their systems but may lack the technical knowledge required to assess whether playbook configurations are legally proportionate or consistent with data protection obligations.
The gap is not resolvable through contract allocation between vendors and deployers, because its source lies in the internal distribution of knowledge and authority within the deploying organisation.
Closing it requires accountable playbook review processes, including legal and compliance sign-off, as a design-stage requirement rather than a post-incident function.

\subsection{Gap C: The Intervention Feasibility Gap}

The intervention feasibility gap describes conditions under which human intervention in SOAR execution is nominally available but practically infeasible.
Most SOAR governance arrangements include human approval steps for high-impact actions and override mechanisms for automated responses.
These mechanisms satisfy the formal requirement for human oversight but may not satisfy its substantive content where the cognitive, temporal and interface conditions make genuine intervention practically impossible.

Under high alert volumes and time-pressured approval queues, analysts may approve SOAR actions without genuinely evaluating proportionality or legality: the approval action occurs without the evaluative judgment it is intended to represent, reducing the override mechanism to a procedural formality.
Governance arrangements must therefore specify minimum conditions for feasible intervention, including adequate context, time and interface clarity, together with a genuine escalation pathway for analysts who wish to withhold approval.
Without these conditions, the oversight mechanism is legally present but operationally absent.

\subsection{Anticipated Objections}

Four objections to the accountability gap framework warrant direct response.

The first is that many organisations already separate SIEM and SOAR governance informally, and that operational teams routinely avoid drastic autonomous actions such as account disablement or host isolation without human review.
This observation is accurate in many current deployments, but it does not resolve the governance concern the framework identifies.
Where separation is informal rather than formally specified, it rests on current operational norms rather than on documented accountability structures, legal analysis or regulatory alignment.
The framework's contribution is not to describe a novel operational practice but to provide the analytical vocabulary and governance specification that makes informal practices formally accountable, auditable and defensible under applicable regulation.

The second objection is that SOAR systems are not sufficiently autonomous to create novel accountability concerns, given that human approval steps exist for most high-impact playbook actions.
This conflates formal presence with substantive control, and in doing so misreads the HOTL condition described in Section~\ref{sec:human-centred}.
Where approval interfaces produce cognitive overload, where playbook triggers depend on opaque SIEM scoring and where the interval between action proposal and execution is measured in seconds, partial autonomy distributes accountability rather than preserving it.

The third objection is that the operational requirement for machine-speed response is incompatible with the governance overhead implied here.
This identifies a genuine tension, which the framework resolves through impact tiering rather than by dismissing operational constraints.
Oversight intensity is calibrated to action severity and reversibility: lightweight oversight is appropriate for low-impact reversible actions, and heavier approval thresholds apply only to irreversible or high-consequence interventions.

The fourth objection is that conventional IT governance and contract law already address the accountability fragmentation the framework identifies.
This underestimates the pipeline accountability problem.
Conventional frameworks allocate responsibility component by component, but the active-decisional accountability gap arises at the interaction between components: harm originates from the relationship between SIEM suppression logic and SOAR triggering thresholds, not from any single component failure, and that interaction-level harm is not resolved by governing each part independently.

\section{The SIEM--SOAR Pipeline and Compound Accountability}

The governance challenge becomes considerably more complex when SIEM and SOAR operate as an integrated pipeline rather than as independent systems.
In the case context, SIEM-scored alerts above a defined confidence threshold populate SOAR playbook queues directly, without additional human filtering.
This architecture amplifies the accountability gap: errors introduced at the SIEM triage stage propagate into SOAR action execution with no structural checkpoint between them.

Two error types interact within this pipeline.
SIEM false negatives, events suppressed below the visibility threshold that represent genuine threats, create omission risk: the analyst never sees the precursor event and the SOAR system is never triggered.
SIEM false positives, events elevated above the threshold by a miscalibrated model, create commission risk: the SOAR system executes a response action on an incorrect evidentiary basis.
In isolation, each is a known limitation of probabilistic security tooling.
In pipeline configuration, they interact to produce compound accountability: a deploying organisation may face simultaneous exposure for a missed threat arising from SIEM suppression and for an unlawful automated response arising from SIEM over-scoring, with the causal contribution of each component distributed across vendors, integrators and internal operators.

Compound accountability is structurally resistant to conventional contractual risk allocation.
Standard vendor contracts allocate responsibility for model accuracy to the vendor, for playbook design to the integrator or deployer, and for operational decisions to the deploying organisation.
In pipeline failure scenarios, however, harm arises from the interaction between systems rather than from any single component failure.
No contractual party owns the pipeline as a governance object.
Closing this gap requires deploying organisations to treat the SIEM--SOAR integration as a distinct governance unit with its own risk assessment, threshold review process and accountability mapping, rather than assuming that adequate component-level governance translates to adequate pipeline-level governance.

Under DORA, a pipeline failure resulting in both a missed threat and a wrongful automated response may attract classification as a major ICT incident.
Governance arrangements that do not treat the SIEM--SOAR pipeline as an integrated ICT risk object may therefore fail DORA's risk management requirements even where individual component governance appears adequate.

\section{Practical Controls and Implications}

The accountability taxonomy maps to a differentiated set of governance controls.
For AI-enabled SIEM, vendors should provide local explanations for individual suppression decisions alongside system-level documentation, and deployers should conduct periodic suppression sample reviews to assess model calibration and detect drift.
For AI-enabled SOAR, a legal and compliance review should confirm the lawful basis for each class of automated action before deployment, with specific reference to GDPR Article~22 where actions affect individual data subjects and to the Computer Misuse Act where playbooks may affect shared infrastructure; all playbook actions should be classified by reversibility, with irreversible actions subject to more stringent oversight thresholds.

For pipeline governance, organisations should maintain a SIEM-SOAR integration risk register that treats the pipeline as a distinct governance object.
Threshold alignment reviews should assess whether the SIEM confidence levels populating SOAR queues are appropriately calibrated to the severity of downstream actions.
Incident response exercises should test pipeline failure scenarios specifically, including both false-negative propagation, where a missed threat leads to delayed response, and false-positive propagation, where an over-scored event triggers a wrongful automated action, to ensure accountability pathways are understood before an incident occurs.

\subsection*{Operational control priorities}
\begin{itemize}
\item \textbf{Passive decisional AI (SIEM):} run suppression sample reviews, require local explanations for individual model outputs, and preserve analyst challenge capacity through manual review rotations.
\item \textbf{Active decisional AI (SOAR):} tier playbooks by impact, review the lawful basis for action types before deployment, and ensure approval interfaces provide adequate context, time and override access.
\item \textbf{Pipeline governance:} maintain a SIEM-SOAR integration risk register, review threshold alignment across the pipeline, and test false-negative and false-positive propagation in incident-response exercises.
\item \textbf{Accountability ownership:} assign named owners across SOC leadership, legal and compliance, data protection and IT risk so that authority, technical configuration and reporting duties remain connected.
\end{itemize}

\section{Limitations and Future Work}

This paper is conceptual and exploratory in character.
It does not offer deployment data, practitioner interview findings or incident analysis, and should not be read as providing settled legal conclusions applicable across all jurisdictions or deployment contexts.
The case scenario grounds the governance argument in a defined regulatory and operational setting; it is not a documentary account of any actual organisation's deployment.
The three-part gap taxonomy and pipeline accountability analysis are proposed as analytical frameworks intended to structure further inquiry rather than as empirically validated findings.

The regulatory analysis addresses the EU AI Act, DORA, GDPR Article~22, FCA/PRA PS21/3 and the Computer Misuse Act as of the time of writing.
The EU AI Act's implementing acts and sector-specific guidance continue to develop, and the application of its risk classification provisions to specific SIEM and SOAR configurations may be clarified through regulatory guidance or enforcement decisions in ways that extend or qualify the analysis offered here.

Three directions are identified for future research.
Empirical investigation of practitioner experience in UK financial services SOCs would test the taxonomy against operational reality and surface gap-closing mechanisms that emerge from practice, providing the grounding that this paper deliberately sets aside as a precondition rather than a deliverable.
Comparative application to other AI-enabled cybersecurity contexts, including fraud detection and insider-threat monitoring, would examine whether the passive and active decisional distinction holds across different threat profiles and regulatory regimes.
Interface and workflow design dimensions of the intervention feasibility gap warrant dedicated empirical study to establish whether specific design choices materially affect the quality and substantive independence of human approval decisions.
Together, these directions would constitute a programme of research capable of validating, qualifying or extending the framework proposed here.

\section{Conclusion}

SIEM and SOAR differ not only in technical function but in the governance demands they place on deploying organisations.
AI-enabled SIEM shapes analyst decision-making through prioritisation and suppression; AI-enabled SOAR may execute consequential operational interventions autonomously, raising oversight requirements and accountability risks of a qualitatively different order.
This paper introduces a three-part taxonomy, comprising the explainability ceiling, the configuration-to-authority gap and the intervention feasibility gap, to identify and address the structural accountability failures that arise when cybersecurity automation moves from passive to active decisional operation.

The analysis carries particular relevance for UK financial institutions operating across UK and EU regulatory regimes.
The EU AI Act provides a more structured framework for human oversight, transparency and deployer accountability than the UK's principles-based approach, and organisations subject to both regimes should align their governance practices with the more demanding EU requirements rather than defaulting to the minimum applicable domestically.

The paper's central contention is that passive and active decisional AI require distinct governance approaches calibrated to their different authority structures, reversibility profiles and legal implications.
Effective oversight depends on human factors conditions that governance frameworks must specify, not merely assume.
The SIEM--SOAR pipeline should be treated as a single, integrated governance object, because accountability failures in this context characteristically emerge from the interaction between its components rather than from the failure of any single part.
As cybersecurity automation becomes more capable and more consequential, governance frameworks must keep pace by aligning oversight mechanisms with the actual level of automated decision-making and action, rather than with the level that administrators or regulators might prefer to assume.

\bibliographystyle{splncs04}
\bibliography{references}

\end{document}